\documentclass[11pt]{article}
\usepackage[margin=1in]{geometry}
\usepackage{booktabs}
\usepackage{amsmath}
\usepackage{xcolor}
\usepackage{hyperref}

\newcommand{\jt}{J/token}

\title{One Run, Several Meters: How LLM-Inference Energy Is Measured\\and What That Does to Joules per Token}
\author{Georgii Kliukovkin}
\date{24 December 2026}

\begin{document}
\maketitle

\begin{abstract}
Papers that report the energy of LLM inference mostly read it from the GPU's own software interface. We ask how
much the choices behind such a number move it. On one consumer RTX~5080 machine we record the same runs with the
NVML energy counter, NVML power samples, a shunt-based DC meter on the card's power cable and slot feed, the CPU
package counter and an AC plug meter. (i)~On this card, a process that reads the
energy counter only at the two ends of its window loses energy when another process reads the counter in between,
while DC power at the card and the integral of NVML power samples do not move. Under a synthetic load on Windows,
over a 60\,s window at 315\,W, the
loss is 5\% with a second reader at 7\,Hz, 7\% at 10\,Hz with random gaps (11\% with periodic gaps, 4--14\% between
runs), 27\% at 37\,Hz and 54\% at 100\,Hz: 2.2--2.4\,J per read at 7, 13 and 37\,Hz and with random gaps at
10\,Hz, and 1.7\,J per read at 100\,Hz. This is consistent with the known under-read of this counter at short read
intervals on consumer cards, reaching a process that did not poll; at 100\,Hz a process that polls itself loses
nearly the same per read (1.74 against 1.73\,J). Under vLLM
serving, where the measuring process also samples NVML power, a background reader polling periodically at 1\,Hz
lowers its counter-based \jt{} by about 1\% and at 10\,Hz by 5--9\% (2--16\% between runs), with throughput within
0.6\%. With CodeCarbon, Zeus or an \texttt{nvidia-smi}
loop at default settings as the second reader we detect no loss in five runs each (the intervals allow up to
0.16\%). (ii)~With no other reader the counter reads above the measured DC power of cable plus slot feed, by
1.4--3.2\% between 168 and 289\,W across five model builds and by 52--62\% at idle; one line through idle and load
is $6.2\,\text{W} + 0.995\,P_{\text{DC}}$. Neither instrument is calibrated, so we cannot say which one is off.
(iii)~On one workload (Qwen3-1.7B, 64 concurrent streams), locking the core clock at 2475\,MHz against about
2800\,MHz unlocked lowers
counter-based \jt{} by 16.4\% (95\% interval 15.2--17.6, five pairs) at 3.9\% higher p95 latency; the
same runs show 17.0\% at the DC meter and 11.7\% at the wall. In a separate run at 32\% of maximum, on one of three
workloads, a 3\% saving at the GPU is a 7\% loss once the CPU package is counted. (iv)~For serving regimes held
out in turn within one session, wall power is predicted from NVML power by one line with a median error of 1.4\%
and a maximum of 4.9\%, between 173 and 293\,W of counter power. To describe the practices these effects bear on, we also
audit 84 items (papers, plus one project page and one news analysis) that report their own measured LLM-inference
energy, coding 24 properties of each measurement from the full text. The codes were assigned by language models
and not by a person; they are exploratory. By these codes 75\% use NVIDIA's management library (NVML), directly or through a tool, 51\%
measure the GPU alone, six take energy from the difference of the NVML energy counter, and two compare a software
reading with a physical meter; whether another process read the counter is not reported by any and was not coded.
All hardware claims are ratios or differences on one machine. We release the codes with their quotations and the traces, and give a reporting checklist.
\end{abstract}

\section{Introduction}

A number such as ``0.1 joules per output token'' looks like a property of a model on a GPU. It is also a property of
how it was measured: which interface was read, how often, over which window, with what else running, and where the
boundary of ``the system'' was drawn. Surveys of the field already establish that software counters dominate and that
a GPU-only boundary misses a large share of system energy~\cite{slr123,luo2026,pasianotto2026}. What is less clear is
the finer practice underneath those two facts, and what each practice is worth in \jt{} when checked against a
physical measurement.

This paper connects the two. We code how 84 items measure LLM-inference energy, at the level of sampling interval,
energy method, measurement window, idle treatment, versions and time source, and we release the supporting
quotations where the text has one (1,139 of 2,016 cells; 1,012 of the 1,143 cells whose code asserts something). We then instrument a single consumer machine so that one run is seen by several meters at
several boundaries, and we measure the effect of the audited practices on that machine.

We do not claim that GPU-only measurement misses system energy, that NVML is the dominant tool, or that this is the
first consumer machine with a plug meter; all three are known~\cite{slr123,tokwatt,luo2026,dauner2026}. The need for common protocols that fix warm-up, idle treatment,
duration and repeats is stated by the review itself~\cite{slr123}. We also do
not claim absolute accuracy: neither the DC meter nor the plug meter is calibrated against a reference instrument.
Our claims are these.

\begin{enumerate}
\item \textbf{The counter's under-read reaches a process that reads it only at window ends.}
Dauner et al.\ showed that a separate process polling this counter at short intervals under-reads on consumer cards
(RTX~4090, RTX~5060~Ti) and not on an A100~\cite{dauner2026}. In their design the process that polls is the one
whose energy is computed, and the reference is integrated NVML power or a wall meter. We separate the two roles:
one process defines the measurement window with two reads, and we vary what another
process reads in between. (In the first series and under serving that process also samples NVML power; the later
controls remove the sampling and show it was not needed.) On our card the end-point reader loses energy at every rate tried, on and off the
counter's 100\,ms grid and with random gaps, and the loss per read is less variable with random gaps than with
periodic ones; at 100\,Hz its mean is nearly that of a self-polling process; three other NVML calls do not cause it; a DC
meter at the card does not move; and under vLLM serving the loss is about 1\% of \jt{} at 1\,Hz and 5--9\% at
10\,Hz (Section~\ref{sec:observer}). It is the same effect seen from a second process, not a new one; what is new
is the separation of the two roles, the reference at the card and the serving \jt{}. We do not know whether any
published number is affected.
\item \textbf{An exploratory audit with evidence.} Fine-grained codes for 84 items with own measurements, coded by
language models in two passes with adjudication and not by a person, with verbatim quotations a reader will be able to check
(Section~\ref{sec:audit}). The quotations make positive codes traceable; agreement between the passes measures
consistency, not validity.
\item \textbf{A characterization of one consumer Blackwell card.} NVML power against DC cable and slot-feed power
across load, locked core clocks and five model builds (Section~\ref{sec:q1a}), a wall-power line
(Section~\ref{sec:wall}), and a clock-lock case in which the saving depends on the boundary
(Section~\ref{sec:clock}). These are supporting measurements, not separate contributions:
\texttt{nvidia-smi} has been compared with an external DC meter before~\cite{yang2023}.
\end{enumerate}

\section{Related work}\label{sec:related}

\textbf{Audits and databases.} A systematic review of 123 studies codes the tool used and whether external hardware
was involved, finding external meters in 6 of them, and calls for standard protocols~\cite{slr123}. TokWatt collects 134 published estimates from 13 sources and flags their
boundaries~\cite{tokwatt}. A review of all 396 papers of AIED 2025 audits reporting of LLM costs in that community~\cite{eduaudit}. None codes the
sampling interval, the energy method, the window, idle treatment or the time source, and none ties a code to a
measured effect.

\textbf{Counters against meters.} Fischer validates CodeCarbon against a plug meter on 20 LLMs served by Ollama; the
plug meter's energy reading is taken at the start and end of each experiment~\cite{fischer2025}. Abstreiter et al.\ calibrate the on-board sensors of a
Raspberry~Pi~5 and a Jetson Orin against a Monsoon monitor by linear regression, over workloads with different power
profiles and periods longer than 100\,ms~\cite{d27}. PIE-P predicts system energy of parallelized LLM inference and
uses a Watts Up Pro as ground truth on a four-GPU server~\cite{piep}. Outside LLM inference, Yang et al.\ profile
\texttt{nvidia-smi} power readings on more than 70 GPUs against an external meter (an ElmorLabs PMD among them) and
find, for example, that on A100 and H100 only 25\% of the runtime is sampled~\cite{yang2023}; open shunt-based
sensors exist~\cite{powersensor3}. \textbf{The NVML energy counter at short read intervals.} Dauner et al.\ sweep the read interval from 0.5\,ms to
1\,s over 588 runs of the NAS Parallel Benchmarks on two A100, an RTX~4090, an RTX~5060~Ti and an RTX~PRO~6000, with a
separate reader process~\cite{dauner2026}. On the RTX~4090 the counter's increment falls below integrated NVML power
by 95.4\% at 0.5\,ms, 75.6\% at 10\,ms, 13.3\% at 100\,ms and 1.6\% at 1\,s; the RTX~5060~Ti behaves alike; the A100
agrees within about 0.2\% at every interval and the RTX~PRO~6000 is closer to the A100. Their external reference is a
wall meter for the whole machine; driver versions are not given; they state that they cannot tell counter, firmware,
driver and API apart. Sardi et al.\ find the counter at 2--25\% of reported power on a Quadro RTX~6000 and on their
reference workstation (an RTX~6000 Ada) when polled at 10\,ms, and do not use it~\cite{sardi2026}. Neither work has a reader that
stays at the window ends while another reader's rate changes, a meter at the card, or an LLM serving load.

\textbf{System share and levers.} GPU telemetry misses a large and configuration-dependent share of node
energy~\cite{luo2026,pasianotto2026}. Ma et al.\ show on an H200 that locking the core clock changes decode energy
by 20--32\% while a power cap barely binds, using the NVML counter checked against integrated NVML
power~\cite{ma2026}. Serving configuration alone moves energy several-fold~\cite{zine2026,chung2026}.

\section{Audit of measurement practice}\label{sec:audit}

\subsection{Corpus}

The sampling frame is the union of the 123 studies of the systematic review~\cite{slr123}, the 13 sources of
TokWatt~\cite{tokwatt} and 53 items we collected ourselves in three slices (benchmarks and widely cited early work;
systems papers from mid-2025 to November 2026; consumer, edge and vendor figures): 189 records. Fifteen duplicates
were removed (174). Our own 53 items were all coded. Of the 121 others, 5 were excluded on the abstract (not an LLM,
2; no energy result, 2; not LLM inference, 1) and 116 were coded. So 169 items were coded in total.

An item enters the practice table if it reports its own measured LLM-inference energy (kind \emph{measured} or
\emph{mixed}) and its full text was read. From our own collection that is 40 items; the other
13 are models, token-factor estimates, disclosures or validation studies outside LLM inference. The 116 others
divide into 45 with own measurements (44 whose full text was read and one left out below), 24 analytical models and accelerator simulators, 3 token-factor
estimates, 3 disclosed numbers without a method, 33 known to us only by abstract, 1 read in part, 6 out of scope on
reading and 1 not codable. Of the 85 eligible items, 84 are in the table: one (a TechRxiv preprint) could not be
obtained in full without passing a bot check and is left out. Two of the 84 are not papers (a benchmark's project
page and a news analysis with a methods note); we say ``items''.

\subsection{Codebook and coding}

The codebook has 24 fields: scope and read depth; kind of figure; boundary; five interface flags (NVML family, RAPL,
BMC or PDU, external meter, other software); sampling interval; validation against a meter; energy method (counter
difference, power integration, a tool's default, meter reading); whether the window is described; engine and its
version; GPU driver and CUDA versions; idle treatment; load regime; headline metric; time source; repeats; GPU
class. The rule for every field is to code only what the paper states; anything else is \emph{not stated}. One
inference is allowed by the instructions: an item that names a tool known to read NVML on NVIDIA hardware
(CodeCarbon, Zeus on NVIDIA, CarbonTracker, \texttt{nvidia-smi}, DCGM) is coded as using the NVML family. Both
groups were coded under the same final rules (codebook v1 with the v1.1 and v1.2 amendments).

\textbf{Who coded.} Language models, not the author. Each item was coded in two passes from the same written
instructions, one by Claude Sonnet and one by Claude Opus, two models of one vendor. Disagreements were adjudicated
against the paper text by a model of the same vendor, with a written reason per cell: Claude Fable 5.2 for 54
cells, and Claude Opus 5.5, the model of pass B, for the 27 cells of two later batches. The
passes were told not to read each other's output; in every batch they ran at the same time on one machine (from the second batch on with separate output
directories), so this separation is by instruction, not by isolation. We therefore call them two passes, not independent coders.

\textbf{Evidence.} A coder attached a verbatim quotation of at most 30 words to a code
when the paper had a sentence for it. All 2,190 quotations of the two passes were found in the source texts by exact
string search (73 texts from arXiv, 11 from publishers, proceedings and project pages; for 11 items the arXiv
preprint of a published paper was read and may differ from the published version). In the final table 1,139 of
2,016 cells carry a quotation: 1,012 of the 1,143 cells whose code asserts
something, and 127 of the 873 cells that record an absence (\emph{not stated}, \emph{no}, \emph{not applicable}). A
quotation cannot show an absence; those codes rest on the coder having read the whole text, which is self-reported.
The 131 asserting cells without a quotation are the read-depth field (84, a statement about the coding, not
the paper) and the sampling value (47, where the quotation sits on the sampling field).

\textbf{Agreement.} The passes agreed on
1,935 of 2,016 cells (96.0\%); the 81 disagreements are in energy method (13), window (9), load regime (8),
boundary (8), metric (7), kind (6), validation (6), driver and CUDA version (10) and fourteen
other cells. By field, Gwet's AC1 runs from 0.82 (energy method) and 0.88--0.90 (window, load regime, boundary,
metric) to 1.0 (most interface flags, time source, repeats). Agreement this high between two
models of one vendor reading the same text is weaker evidence than agreement between unrelated coders, and it says
nothing about errors both make.

\textbf{Things a reader should know about the coding.} (1)~Where both passes quoted for a cell, the quotation was
identical in about half of the cells (267 of 546 in the first batch); line-bound quoting makes this likely, and it
does not prove independence. (2)~In one batch of three items the hand-back of pass A named three of its codes
before pass B was written. (3)~In another batch one pass-A coder ran a second pass-A coder's helper script by
mistake, which rewrote that coder's three files from its own data; no codes crossed between passes as far as the
logs show. (4)~An earlier coding round of 2 December covered the 116 outside items under the first version of the
instructions, with raw agreement 0.84 over all 24 fields and all 116 items, abstract-only ones included; its
quotations were lost, which is why 44 of those items were coded again here. The new codes differ from the old in 44
of 1,012 cells (4.3\%; 23 fields, the old file has no sampling value). The two agreement figures are from different
instructions and item sets and are not comparable.

\textbf{No human coding.} No paper was coded by a person. As an outside check, a model of a different vendor
(OpenAI GPT-6 through the Codex command-line tool) coded a random sample of 20 items from the same instructions,
one item per run, with only the instructions and the paper texts in its working folder; this separation is again by
instruction and folder, not by isolation. Its codes were copied unchanged and were not revised after the
comparison. It agrees with the final codes in 450 of 480 cells (93.8\%; we give no interval, since the cells of one paper are
not independent), and all 326 of its quotations were found in the texts. Eighteen
of the 24 fields agree in 19 or 20 of 20 items, among them every interface flag, the sampling fields, validation
against a meter, energy method, window and time source. The weakest are idle treatment (15 of 20: in four items
the third pass read the window as excluding idle where the final code is \emph{not stated}), kind of figure (16 of
20: three items \emph{mixed} against \emph{measured}), boundary and load regime (17 of 20 each), driver version (18 of 20), and read depth
(15 of 20), which describes the coding and not the paper: the third coder reported reading five items through filtered excerpts and not in full. One item accounts for seven of the 30 differences: the
third pass reads its energy as derived from token counts and not measured; without that item the table would
show 62 of 83 for the NVML family and 43 of 83 for the GPU-only boundary. A disagreement does not say which coder
is wrong. The shares for idle treatment, boundary and kind below should be read with these rates in mind
(15, 17 and 16 of 20); the four idle disagreements all go one way, so \emph{idle not stated} may be overcounted.
For 27 cells the adjudicator was the model of pass B, which may favour its own reading. Once the quotations are released a reader can check any positive code against its quotation;
every share below is a model-coded figure.

\subsection{What the papers report}

\begin{table}[t]
\centering\small
\begin{tabular}{lrr}
\toprule
Practice & count & \% \\
\midrule
Boundary is the GPU alone & 43 & 51 \\
Uses the NVML family & 63 & 75 \\
Sampling interval stated & 35 & 42 \\
Cumulative reading taken at window ends only & 5 & 6 \\
Energy method not stated$^{\dagger}$ & 24 & 29 \\
Measurement window described & 72 & 86 \\
Compares a software reading with a physical meter & 2 & 2 \\
Uses an external meter at all & 9 & 11 \\
Engine version stated & 26 & 31 \\
GPU driver version stated & 7 & 8 \\
CUDA version stated & 12 & 14 \\
Idle treatment not stated$^{\dagger}$ & 53 & 63 \\
Time source named or checked & 6 & 7 \\
Number of repeats stated ($>1$) & 35 & 42 \\
\bottomrule
\end{tabular}
\caption{Measurement practice in 84 items with their own measured LLM-inference energy, as coded by language models.
$^{\dagger}$Rows that count an absence; a quotation cannot support them. The complement of every other row is
also an absence.}
\label{tab:audit}
\end{table}

Table~\ref{tab:audit} gives the counts. About half of the items measure the GPU alone; 7 do not state a boundary.
Three quarters read the NVML family. Two compare a software reading with a physical meter:
Fischer~\cite{fischer2025}, who reads a plug meter at the start and end of each experiment against CodeCarbon, and
Abstreiter et al.~\cite{d27}, who calibrate on-board sensors of edge devices. Thirteen
more check a model or a simulator against their own software readings. Six name or check the time source.

Energy method against sampling: 39 items integrate power samples (28 state the interval, 11 do not), 13 rely on a
tool's default, 6 difference the NVML energy counter (4 at window ends only, 2 every 100\,ms; the five end-point readings of Table~\ref{tab:audit} are these 4 and one plug meter), 2 read a meter (one states an interval) and 24
do not say (4 of them state an interval). All 6 that difference the counter ran on datacenter GPUs, the class on
which Dauner et al.\ saw no under-read~\cite{dauner2026}. Whether another process read the counter during a
measurement is not a codebook field; we did not assess it. Idle: 53 not stated, 12 trimmed by the window, 8 measured
and not subtracted, 6 included deliberately, 5 subtracted. Hardware: 56 datacenter or workstation cards, 13 edge
devices, 7 mixed, 7 consumer GeForce, 1 without a GPU.

\subsection{Limits of the audit}

The coders and the adjudicator were models of one vendor, and nobody coded the papers by hand. Quotations make a
positive code checkable; they do not make it right, and they say nothing about absences. The corpus is energy
papers by construction, so its shares describe papers that report inference energy, not LLM serving studies in
general. Thirty-three items are known only by abstract. The corpus is not a random sample of the literature.

\section{Testbed}\label{sec:testbed}

One desktop (a prebuilt MSI Aegis~ZS2): MSI GeForce RTX~5080 (16\,GB), AMD Ryzen~9 9900X. It boots Windows with WSL2 (NVIDIA driver 621.24)
or native Ubuntu Server 26.04 (kernel 7.0.0-44, driver 620.73.04, open kernel module). Serving uses vLLM 0.34.0 with
torch 2.14.0+cu130 and Qwen3-1.7B in BF16 at a fixed snapshot; prefix caching is off, inputs are random token ids,
output length is fixed. Load is closed-loop, except for six open-loop configurations of the core grid
(Section~\ref{sec:q1a}).

\begin{table}[t]
\centering\small
\begin{tabular}{lll}
\toprule
Stream & Boundary & How it is read \\
\midrule
NVML energy counter & GPU board, vendor-defined & at window ends only, unless stated \\
NVML power (\texttt{GetPowerUsage}) & GPU board & every 20\,ms, integrated \\
ElmorLabs PMD2X, 12V-2x6 input & DC into the card's cable & every 10--50\,ms, integrated \\
PMD2X PCIe input via a slot adapter & DC into the slot & same \\
RAPL package counter & CPU package & 1\,Hz (Ubuntu only) \\
Shelly Plug US Gen4 & AC, whole machine & power at 1\,Hz \\
\bottomrule
\end{tabular}
\caption{Streams available. RAPL only on native Ubuntu; the slot-feed channel only from 22 December 2026 (before
that a fitted offset, Section~\ref{sec:observer}); the plug meter on Windows runs and in the Linux observer series, not in the Ubuntu clock-lock series.}
\label{tab:streams}
\end{table}

The PMD2X reports averaged power: its frame content changes about every 0.5--0.8\,s under dense polling, so it serves
as an energy reference over windows of 45--60\,s, not as a timing reference. The sum of its six per-wire readings
matches its cable channel within 0.3\,W. From 22 December the slot is fed through a BENCHLAB slot adapter from a
PMD2X input, so slot power is measured; in earlier runs the reference was the cable integral plus an offset fitted
on cells with no second reader, which makes the mean of the ``no reader'' cells zero by construction there. Whether the adapter's 3.3\,V rails pass through the measured
input is not confirmed. Neither meter is calibrated against a reference instrument; the PMD2X's stated maximum current error is
$\pm0.5$\,A at 10\,A, about $\pm6$\,W at 12\,V, a figure given at one current that does not bound the error over the range used here. The discrepancies below are
reported for their repeatability (sd at most 0.43\,W), not as an error of either instrument. WSL2 guest clocks ran 5--7\%
fast in one early night run; all windows here are timed on the Windows host or on native Linux, and on Linux the
clock offset was logged (chrony, 0.4\,ms).

\section{Measurements}

\subsection{NVML power against DC power at the card}\label{sec:q1a}

\begin{table}[t]
\centering\small
\begin{tabular}{llrrrrr}
\toprule
Core clock & Load & NVML & Cable & Slot feed & NVML $-$ cable & NVML $-$ (cable + slot) \\
\midrule
unlocked ($n=5$) & 25\% & 103.4 & 98.2 & 1.45 & 5.2 & $3.8\pm0.43$ \\
 & 50\% & 196.2 & 191.5 & 1.69 & 4.8 & $3.1\pm0.20$ \\
 & 100\% & 312.9 & 308.3 & 1.93 & 4.6 & $2.6\pm0.09$ \\
2475\,MHz ($n=5$) & 25\% & 103.6 & 96.1 & 1.45 & 7.5 & $6.0\pm0.07$ \\
 & 50\% & 141.7 & 134.7 & 1.68 & 7.0 & $5.3\pm0.06$ \\
 & 100\% & 227.6 & 221.5 & 1.73 & 6.0 & $4.3\pm0.10$ \\
2300\,MHz ($n=2$) & 25\% & 94.4 & 86.9 & 1.45 & 7.5 & 6.1 \\
 & 50\% & 129.2 & 121.5 & 1.67 & 7.7 & 6.0 \\
 & 100\% & 193.6 & 185.7 & 1.69 & 7.9 & 6.2 \\
2100\,MHz ($n=2$) & 25\% & 44.0 & 37.4 & 0.73 & 6.6 & 5.9 \\
 & 50\% & 102.8 & 96.5 & 1.48 & 6.3 & 4.9 \\
 & 100\% & 167.0 & 160.0 & 1.69 & 7.0 & 5.3 \\
1920\,MHz ($n=2$) & 25\% & 52.1 & 46.7 & 1.09 & 5.5 & 4.4 \\
 & 50\% & 99.8 & 94.4 & 1.48 & 5.4 & 3.9 \\
 & 100\% & 153.3 & 147.1 & 1.69 & 6.2 & 4.6 \\
\bottomrule
\end{tabular}
\caption{Mean power in watts on a synthetic ladder (matrix multiplication at 25/50/100\% duty, 45\,s steps, first
10\,s of each step dropped), Windows, 22 December 2026: NVML \texttt{GetPowerUsage} sampled every 20\,ms, PMD2X cable
channel and PMD2X slot-feed channel. Last column: mean $\pm$ sd over cells. Recomputed from the raw files by
\texttt{clocklock-pmd/slot\_split.py}; the idle steps are in \texttt{slot\_split.txt}.}
\label{tab:ladder}
\end{table}

Table~\ref{tab:ladder} compares NVML power with the DC measurement at two boundaries. Against the cable alone, NVML
reads 4.6--7.9\,W higher under load. Against cable plus slot feed it reads 2.6--6.2\,W higher. Three things are
visible. The discrepancy does not scale with power: it is smallest at the highest power (2.6\,W at 313\,W), and across all 15 load
cells from 44 to 313\,W it stays between 2.6 and 6.2\,W. It is repeatable within a setting (sd at most 0.43\,W under load). And it is not
one constant: it is 2.6--3.8\,W with the clock unlocked and 3.9--6.2\,W with the clock locked. As a fraction of
power, against cable plus slot feed, it is 0.8\% at full load unlocked, 2--3\% at full load with a locked clock,
and up to 13\% of the NVML reading at the lowest load cell (5.9 of 44.0\,W; 15.5\% of the DC reading).
At idle it is 5--8\,W of 21--34\,W, with a larger spread.

Under vLLM on native Ubuntu (54 cells; Section~\ref{sec:clock}) NVML power minus cable-plus-slot-feed is 4.8\,W on
average (sd 0.7, range 3.7--6.1).

We do not attribute this discrepancy. Neither instrument is calibrated; the slot adapter also has 3.3\,V rails, and
we have not confirmed whether they pass through the measured input, so the DC side may miss some slot power.
The slot-feed channel reads 0.25\,W at idle and 0.73--1.93\,W under load, so the DC boundary here is ``cable plus
the 12\,V slot feed as measured''. What a reader of \jt{}
can take from this card: the two instruments agree within about 1\% at full power with the clock unlocked and differ by several percent
with a locked clock or at low power, so a comparison across power levels depends on which one is used.

With no other reader, the increment of the NVML energy counter and the integral of \texttt{GetPowerUsage} agree
within 0.1\% over 60\,s windows, on both operating systems.

On the core grid (five model builds: Qwen3-1.7B, Qwen3-4B, Qwen3-8B-FP8, Qwen3-8B-AWQ, Llama-3.1-8B-FP8; 36 serving
configurations, one of them the reference and 35 contrasted with it; one 180\,s window each in three engine
launches run one after another in a single 10.5-hour session, under Windows and WSL2) the counter
reads 1.4--3.2\% above the measured DC power of cable plus slot feed in every loaded cell, between 168 and 289\,W
of DC power, and each cell's log ratio to the reference cell repeats between launches with a standard deviation of
at most 0.22\%. At idle the counter reads
16.8--17.3\,W against 10.4--11.3\,W on the DC side, a
ratio of 1.52--1.62. One line through idle and load is $P_{\text{counter}} = 6.2\,\text{W} + 0.995\,P_{\text{DC}}$
(90\% interval of the intercept over the three launches 6.14--6.31\,W, residual s.d.\ 0.4\,W); fitted on the load
windows alone it is $9.2\,\text{W} + 0.983\,P_{\text{DC}}$ (intercept 8.2--10.2\,W). Inside the load range the load-only fit puts the difference at about 6.3\,W falling to 4.3\,W, the pooled fit at
about 5.4\,W falling to 4.8\,W. Without the slot channel the
pooled intercept is 6.5\,W and the
slope 1.002. The equivalence test specified before the runs (every cell's 90\% interval of the log ratio to the reference cell
inside $\pm\log 1.05$) holds for all 35 cells, the widest interval end being 0.012. One of them
(Llama-3.1-8B-FP8, one stream, 128 output tokens) carried NVML's software power-cap flag in two of its three
windows; it was measured three more times under a rule written before those launches and is tested on its three
windows without the flag, of six. That test mixes two sessions and two kinds of reference: the extra launches ran
5.6 hours later and are paired with the reference repeat at the start of their own launch, where the counter-to-DC
ratio read 0.21\% lower and \jt{} 1.2--1.5\% higher than in the first session. The calibration night the protocol requires before a ``constant'' verdict
was not run, and the slot rails are unconfirmed. We therefore report gain and offset and do not claim a constant
ratio. The contrast specified before the runs for
``varies'' is not met (log ratio $-0.0004$, 90\% interval $-0.0016$ to $+0.0008$). The deviations from the protocol
are listed in the measurement notes. The calibration night would test the PMD2X for nonlinearity; without it the
gain and offset are those of an uncalibrated meter.

\subsection{Reading the counter changes the counter}\label{sec:observer}

\textbf{Design.} A ``victim'' process reads the energy counter only at the two ends of a 60\,s window and integrates
\texttt{GetPowerUsage} at 20\,ms. An ``aggressor'' process on the same machine polls the energy counter at a set
rate, or makes a control call. The reference is the PMD2X cable integral plus a fitted offset (4.1\,W at full load on Windows): the mean
difference between the counter and the cable integral in the cells with no second reader. It absorbs slot power and
the NVML-minus-DC discrepancy of Section~\ref{sec:q1a} together. Five runs per cell,
order shuffled with a fixed seed. Run ledger: 56 runs on Windows (10 cells of 5 at two loads, and 6 recovery runs) and
60 on Linux (12 cells of 5), all kept; two control series on Windows of 30 and 75 runs, all kept. One earlier Linux
launch was aborted by an orchestrator fault (an output pipe filled) and is excluded whole. Because the offset is fitted on the ``none'' cells, their mean is zero by construction; they serve as the baseline
and every other row is a difference from it, in which the offset cancels. The Windows columns of both tables
below, and every Windows number of the first series in this subsection, were recomputed from the per-sample files
(208 runs: the 161 Windows runs of the ledger behind Table~\ref{tab:observer} and its controls, and 47 vLLM
runs, 45 serving runs of Table~\ref{tab:monitor} and two idle runs; they reproduce the
session's energies to $10^{-12}$; all table cells match). The Linux column was recomputed
the same way from the raw arrays of its 60 runs (largest relative difference $4\times10^{-14}$\%; all six rows match).

\begin{table}[t]
\centering\small
\begin{tabular}{lrr}
\toprule
Second reader & Windows, driver 621.24 & Linux, driver 620.73.04 \\
\midrule
none (baseline) & ref. ($-0.09\ldots+0.05$) & ref. ($-0.09\ldots+0.09$) \\
energy counter, 1\,Hz & $-0.60$ ($-0.96\ldots-0.11$) & $-0.94$ ($-1.46\ldots-0.31$) \\
energy counter, 10\,Hz & $-6.44$ ($-9.72\ldots-3.92$) & $-7.81$ ($-11.73\ldots-1.44$) \\
energy counter, 20\,Hz & $-11.29^{\ast}$ ($-16.23\ldots-8.12$) & $-21.86$ ($-27.03\ldots-14.61$) \\
energy counter, 100\,Hz & $-57.21$ ($-67.76\ldots-44.32$) & $-82.66$ ($-88.29\ldots-71.42$) \\
\texttt{GetPowerUsage}, 1\,kHz & $+0.06$ & $-0.04$ ($-0.09\ldots+0.03$) \\
\bottomrule
\end{tabular}
\caption{Deviation of the victim's counter increment from the DC reference, \% (mean, min\ldots max, $n=5$), full
synthetic load; the ``none'' row is the baseline by construction. $^{\ast}$From the second Windows control series,
run on another night with its own baseline; not directly comparable with the rows around it.}
\label{tab:observer}
\end{table}

\textbf{Result.} The victim's counter increment falls with the aggressor's read rate (Table~\ref{tab:observer}),
while the victim's integral of NVML power stays close to the reference: cell means within 0.09\% on Windows and
0.19\% on Linux, single runs within 0.23\% and 0.37\%. The
cable integral alone, with no offset, changes at full load by at most 0.30\% (Windows) and 0.33\% (Linux) between
cell means; single Windows runs reach 0.88\%. The wall reading shows no fall that follows the read rate: on
Windows it changes by $-1.6$ to $+3.9$\,W between cells (under 0.9\%), on Linux at full load by $+0.1$ to
$+4.0$\,W, the largest rise at 100\,Hz. A rise is what the reading process's CPU work would give; we did not
measure that work. The counter is lowered, not the reference raised. (At half
load on Linux the synthetic load itself was unstable, and cable power differed between cells by 1--11\%; the table
is full load, and each run is compared with its own cable integral.)

\textbf{Both readers see the same loss.} In 25 Windows control runs with an aggressor,
the aggressor's own increment over the victim's window equals the victim's to 0.0\,J, and so it does in the 10
Linux runs at 100\,Hz: there is one counter. Two aggressors at
50\,Hz lose about as much as one at 100\,Hz ($-49.3\%$ and $-51.6\%$). An aggressor inside WSL2 has the same effect
as one on the host ($-50.5\%$).

\textbf{The three other calls we tried do not do it.} \texttt{GetTemperature} and \texttt{GetUtilizationRates} at 100\,Hz leave
the counter at $+0.02\%$ and $+0.04\%$; \texttt{GetPowerUsage} at 1\,kHz leaves it within 0.15\%, though that
aggressor adds 18--20\,W at the wall on Windows and 22\,W on Linux at full load.

\textbf{The loss grows with the read rate.} In this first series the loss per read is 1.6--2.4\,J on
Windows at 315\,W from 1 to 100\,Hz (per requested read; read counts were not logged there) and 2.5--3.5\,J on
Linux (per logged read; 8--11\,ms of energy), with a large spread between runs at 10\,Hz and above. All rates
were periodic. The controls below log every read on Windows and add random gaps.
Operating system and
driver version changed together, so the Windows--Linux difference cannot be assigned to either. At 1\,Hz the effect
is small but distinguishable: in a Windows control series of 20 pairs of runs with and without a 1\,Hz reader, the counter
reads $0.62$ points lower with the reader (95\% CI $-0.79$ to $-0.45$; all 20 pairs negative), while the victim's
power integral in the same pairs moves by $-0.003$ points (95\% CI $-0.021$ to $+0.016$).

\textbf{It does not come back.} With the aggressor active for the first 60\,s of a 120\,s window, the counter is
$-54.3\%$ in the first half and $+0.01\%$ in the second.

\textbf{Mechanism, as far as observed.} The counter updates every 100.0\,ms, as Dauner et al.\ also report. Its increment depends on the phase of
the read within a 20\,ms step, falling from about 31.2 to 28.1\,J within the step. A read does not reset the whole
100\,ms accumulation. With an update every 100\,ms, at most one read in ten at 100\,Hz can see a new value, yet the loss there is
1.7\,J per read counted over all reads (Table~\ref{tab:controls}); we cannot say which reads carry it. A read
discarding part of the current 20\,ms sub-interval would fit the data; this is a hypothesis, and we do not claim a cause.

\begin{table}[t]
\centering\small
\begin{tabular}{rrrr}
\toprule
Concurrency & Monitor at 1\,Hz & Monitor at 10\,Hz & Tokens/s change \\
\midrule
4 & $-0.95$ ($-1.77\ldots-0.24$) & $-9.21$ ($-15.00\ldots-2.29$) & $\pm0.3\%$ \\
16 & $-0.89$ ($-1.58\ldots-0.27$) & $-4.94$ ($-8.37\ldots-2.69$) & $\pm0.4\%$ \\
64 & $-0.55$ ($-0.90\ldots-0.27$) & $-9.46$ ($-16.29\ldots-2.73$) & $\pm0.6\%$ \\
\bottomrule
\end{tabular}
\caption{vLLM serving Qwen3-1.7B (256 tokens in, 128 out, closed loop), Windows host with the server in WSL2,
driver 621.24, 6 December 2026, load generator on the same machine: deviation of \jt{} computed from the NVML
counter when a background monitor also reads the counter, \% of the DC reference (mean, min\ldots max, $n=5$). The
cells with no monitor are the baseline (mean zero by construction, offset fitted on them per concurrency): 0.291, 0.102 and
0.055 \jt{} at 738, 2,441 and 5,428 tokens/s.}
\label{tab:monitor}
\end{table}

\textbf{On real serving.} Table~\ref{tab:monitor} repeats the test under vLLM. A monitor that reads the counter periodically, once
a second, lowers counter-based \jt{} by about 1\%; at 10\,Hz by 5--9\%, with a spread from 2\% to 16\% between runs.
Cable power stays within 1\% and throughput within 0.6\% between cells, so the 10\,Hz loss is well outside what the
reference can hide; the 1\,Hz loss is of the size of that bound and rests on the paired test above and on the
victim's own power integral, which stays within 0.3\% of the reference in the monitor runs. Nothing in the serving
metrics shows that the energy figure moved. The no-monitor cells of this series are also the source of
Section~\ref{sec:wall}.

\textbf{Controls on a measured reference.} A second series (23 December 2026, Windows, driver 621.24; 130 runs of
60\,s in randomised blocks, none discarded) repeats the test with the slot feed measured instead of fitted and the
no-reader runs of the same session as the reference. The harness makes no NVML call while a window is open, with
one exception: its periodic status query (an \texttt{nvidia-smi} call for memory and utilisation) fell inside nine
windows; those runs are kept, and a control with that query every second had no detectable effect (below). The
rule for reading it was fixed before the runs: a cell loses when all its runs lie below every no-reader run of
its stage (ten runs at each load) and its mean is further from their mean than twice their range (the range is 0.32\% at full load and 1.86\% at half load,
so the thresholds are 0.64\% and 3.7\%). The table gives deviations from the no-reader runs of the same randomised block; the
means by stage are the same. Every read of
every scripted second reader was logged with its time and duration; losses are divided by the reads that fell inside the
window (Table~\ref{tab:controls}).

\begin{table}[t]
\centering\footnotesize\setlength{\tabcolsep}{3pt}
\begin{tabular}{lrrrr}
\toprule
Reader between the two reads & Reads & Call, $\mu$s & Deviation, \% & J per read \\
\midrule
\multicolumn{5}{l}{\emph{Victim reads the counter at the two ends and makes no other NVML call; 315\,W}} \\
none ($n=10$) & 0 & -- & ref. ($-0.10\ldots+0.10$) & -- \\
7\,Hz periodic & 420 & 297 / 1,075 & $-5.14$ ($-5.50\ldots-4.51$) & 2.33 (2.08\ldots2.46) \\
10\,Hz periodic & 600 & 292 / 352 & $-11.30$ ($-14.26\ldots-3.54$) & 3.59 (1.15\ldots4.55) \\
10\,Hz jittered & 593--612 & 286 / 1,164 & $-7.36$ ($-7.63\ldots-7.06$) & 2.33 (2.23\ldots2.41) \\
10\,Hz Poisson & 568--602 & 284 / 1,196 & $-6.86$ ($-7.17\ldots-6.57$) & 2.24 (2.19\ldots2.33) \\
13\,Hz periodic & 780 & 284 / 1,103 & $-9.58$ ($-10.12\ldots-8.59$) & 2.34 (2.09\ldots2.45) \\
37\,Hz periodic & 2,220 & 280 / 1,139 & $-27.32$ ($-27.97\ldots-26.83$) & 2.35 (2.31\ldots2.40) \\
100\,Hz periodic & 6,000 & 261 / 711 & $-54.36$ ($-64.82\ldots-44.62$) & 1.73 (1.43\ldots2.06) \\
100\,Hz jittered & 5,960--6,002 & 269 / 1,076 & $-53.50$ ($-54.67\ldots-52.14$) & 1.70 (1.66\ldots1.74) \\
\multicolumn{5}{l}{\emph{Victim also samples \texttt{GetPowerUsage} every 20\,ms (the design of Table~\ref{tab:observer})}} \\
none & 0 & -- & $-0.03$ ($-0.16\ldots+0.04$) & -- \\
10\,Hz periodic & 599--600 & 296 / 346 & $-6.36$ ($-11.42\ldots-3.23$) & 2.01 (0.99\ldots3.64) \\
100\,Hz periodic & 5,998 & 269 / 928 & $-51.28$ ($-66.46\ldots-42.63$) & 1.63 (1.35\ldots2.10) \\
\multicolumn{5}{l}{\emph{One process reads its own counter; energy is its last read minus its first}} \\
10\,Hz periodic & 599 & 418 / 611 & $-5.75$ ($-9.51\ldots-1.28$) & 1.83 (0.40\ldots3.07) \\
100\,Hz periodic & 5,999 & 258 / 585 & $-54.61$ ($-62.64\ldots-42.22$) & 1.74 (1.35\ldots1.99) \\
\multicolumn{5}{l}{\emph{End-only victim at half load, 190\,W (no-reader runs $-0.93\ldots+0.93$, $n=10$)}} \\
10\,Hz periodic & 600 & 1,343 / 1,683 & $-5.01$ ($-11.31\ldots-1.15$) & 0.96 (0.31\ldots2.13) \\
100\,Hz periodic & 6,000--6,001 & 358 / 3,000 & $-37.16$ ($-45.31\ldots-31.86$) & 0.71 (0.61\ldots0.87) \\
\bottomrule
\end{tabular}
\caption{Controls of 23 December 2026 on the RTX~5080, Windows, driver 621.24, synthetic load: deviation of the
victim's counter energy over DC energy (cable plus measured slot feed) from the no-reader runs of the same block,
\% (mean, min\ldots max, $n=5$), and energy missing per read that was logged inside the window. Reads: reads logged inside the window. Call: median and 95th percentile of the duration of one read. Jittered: gaps
uniform between 0.5 and 1.5 periods; Poisson: exponential gaps. One half-load 100\,Hz run has a doubtful window
length (a clock step); without it the cell is $-38.5\%$.}
\label{tab:controls}
\end{table}

All twelve cells in which a second process reads between the victim's two reads lose by the rule; the two
self-reader rows are another design and are compared per read. Four observations.
\emph{The victim's own power sampling is not needed.} A victim that makes two counter reads and nothing else loses
as the sampling victim does (at 100\,Hz, 1.73 and 1.63\,J per read, each with a run-to-run range of 0.6--0.75\,J),
and the sampling victim without a second reader loses nothing ($-0.03\%$).
\emph{Harmonic rates are not needed either.} At 7, 13 and 37\,Hz and with jittered or Poisson
gaps at 10\,Hz the loss is 2.2--2.4\,J per logged read (7.1--7.5\,ms of energy at 315\,W). With periodic gaps at
10\,Hz it varies between 1.15 and
4.55\,J per read from run to run (standard deviation 1.40\,J against 0.08\,J jittered), and likewise at 100\,Hz
(0.24 against 0.04\,J). A reader that keeps one phase against the counter's 100\,ms update for a whole window
would behave so; we did not set the phase, so this is a reading of the spread and not a tested cause.
\emph{The loss per read is not a constant.} At 100\,Hz it is 1.70\,J with jittered gaps against 2.33\,J at 10\,Hz,
and at half load it is 0.7--1.0\,J.
\emph{At 100\,Hz one reader polling itself loses the same.} A single process that reads its own counter at 100\,Hz
loses 1.74\,J per read, and an end-only reader loses 1.73\,J per read to a second process: nearly identical
means, each from five runs with a standard deviation of 0.24\,J. At 10\,Hz with periodic
gaps the two means are 1.83 and 3.59\,J with overlapping ranges (0.40--3.07 and 1.15--4.55), which does not
resolve them; a self-reader with random gaps was not run. On this card the data are therefore consistent with the
cross-process loss being the single-reader under-read of Dauner et al.\ reaching a process that did not poll, and
show it at 100\,Hz.

\textbf{Five tool configurations at their defaults.} As the second reader we ran \texttt{nvidia-smi -l 1}, an
\texttt{nvidia-smi} power query every 100\,ms, a new \texttt{nvidia-smi} query process every second (the harness's
own status query), CodeCarbon
3.3.3 (offline tracker, defaults: a measurement every 15\,s) and Zeus 0.17.0 (10\,s windows back to back), five runs
each; three of the five configurations are \texttt{nvidia-smi}. We detect no loss for the end-only victim in any:
the means lie between $-0.03\%$ and $+0.05\%$, and the 95\% intervals of the difference from the no-reader runs
allow a loss of at most 0.08\% for the \texttt{nvidia-smi} loops, 0.10\% for CodeCarbon and 0.16\% for Zeus. This is
no detectable effect on the end-point reader in five runs, not a zero, and it says nothing about the accuracy of
the energy these tools report themselves. Which NVML calls these tools made, and how often, was not logged.
DCGM was not measured (it does not install on this machine). The \texttt{nvidia-smi} queries ask for power,
utilisation, temperature or memory, calls of the kind that cost nothing in the first series.

\textbf{What is not excluded.} (a)~The 100\,Hz result is for a synthetic load only. (b)~The controls are one card,
one driver and Windows; the Linux column of Table~\ref{tab:observer} was not repeated. (c)~DCGM, and other versions
or settings of the tools. (d)~Why a read costs what it costs: the controls measure the loss per read, not its
cause. (e)~Equality of the self-reader and the cross-process loss at rates other than 100\,Hz. (f)~Whether any
published measurement had a second reader of the counter.

\textbf{Link to the audit.} A second process that polls the energy counter is such a monitor. Six audited items difference the counter and two of them state a 100\,ms read interval; all six ran on datacenter
GPUs, where the under-read has not been seen~\cite{dauner2026}, so we have no reason to think their numbers are
affected. The integral of power samples was unaffected in every cell we ran, and reading the counter
only at the ends of a window with no other reader agreed with it within 0.1\%.

\subsection{A worked case: locking the core clock}\label{sec:clock}

Ma et al.\ leave open whether a core-clock lock saves decode energy with CUDA graphs on a consumer
card~\cite{ma2026}. We ran three closed-loop workloads (concurrency, input, output): chat (8, 256, 128), long
(4, 8000, 128) and batch (64, 256, 512), unlocked and locked at 2475, 1920, 1425 and 990\,MHz (0.80, 0.62, 0.46 and
0.32 of the card's maximum), 15\,s warm-up and 60\,s windows, 54 cells, once under WSL2 (counter only) and once on
native Ubuntu with the PMD2X and RAPL. The success rule was frozen before the first run: at least 15\% fewer joules
per output token at no more than 1.05$\times$ the unlocked p95 latency, on at least one workload with CUDA graphs.

\begin{table}[t]
\centering\small
\begin{tabular}{llrrrr}
\toprule
Workload & Clock & Counter & DC (cable + slot feed) & GPU + CPU package & p95 ratio \\
\midrule
batch & 2475 & 16.7\% & 17.2\% & 15.2\% & 1.040 \\
 & 1920 & 28.7\% & 30.0\% & 25.5\% & 1.205 \\
 & 1425 & 23.6\% & 24.9\% & 17.6\% & 1.602 \\
 & 990 & 12.9\% & 14.8\% & 3.4\% & 2.294 \\
chat & 2475 & 13.6\% & 14.1\% & 12.7\% & 1.052 \\
 & 1920 & 23.8\% & 24.8\% & 20.1\% & 1.264 \\
 & 1425 & 17.2\% & 18.1\% & 10.3\% & 1.674 \\
 & 990 & 3.2\% & 5.7\% & $-7.0\%$ & 2.387 \\
long & 2475 & 17.6\% & 18.5\% & 16.6\% & 1.080 \\
 & 1920 & 28.9\% & 29.7\% & 25.0\% & 1.341 \\
 & 1425 & 24.0\% & 25.6\% & 18.3\% & 1.792 \\
 & 990 & 13.7\% & 17.2\% & 5.8\% & 2.570 \\
\bottomrule
\end{tabular}
\caption{Saving in joules per output token against the unlocked card, CUDA graphs, two repeats per locked cell and
four unlocked anchors per workload, native Ubuntu, 22 December 2026 (slot feed measured), by three measurements of
the same runs; means of the two repeats (per-repeat values and the 18 eager-mode cells are in the release). Spread of the unlocked anchors: 2.6\% (batch), 2.8\% (chat), 1.3\% (long). The earlier WSL2 run, counter
only, gave 16.6\%, 13.6\% and 17.4\% at 2475\,MHz with p95 ratios 1.037, 1.045 and 1.076.}
\label{tab:clock}
\end{table}

The 54 cells are 36 with CUDA graphs (per workload four unlocked anchors and four locked settings twice) and 18 in
eager mode (two anchors and four settings once). As point estimates the frozen rule is met on batch and only there
(Table~\ref{tab:clock}), in both environments. The margin over the threshold is 1.7 points by the counter and 0.2
points with the CPU included, both inside the 2.6\% spread of the unlocked anchors, so with two repeats (16.5\% and 16.9\% by the counter) that table alone is a
pass within the run-to-run spread. We therefore repeated the batch cell as five interleaved pairs, unlocked and
2475\,MHz requested, 2460\,MHz observed, against about 2804\,MHz unlocked (23 December 2026, Windows host with vLLM under WSL2): the saving is 16.4\% by the counter (95\%
$t$-interval 15.2--17.6; every pair at or above 15.2\%), 17.0\% by DC (15.7--18.2) and 11.7\% at the wall
(10.6--12.7), at a mean p95 ratio of 1.039 (1.038--1.039 over the pairs). The rule is met as observed, with an
interval whose lower end is 0.2 points above the threshold; with the caveats that follow, that clearance is
fragile. Three pairs taken on a warm card agree within 0.1 points (16.2--16.3\%); the two pairs that
each came first after an engine start give the ends of the range (15.2\% and 17.9\%), and one of those is from an
earlier launch (without it 16.7\%, 15.4--17.9, $n=4$). \jt{} drifts up by 1--3\% as the card warms and four of
the five pairs ran the unlocked cell first, so the drift does not cancel. What the data do support: a saving of roughly 14--18\% at 2475\,MHz
on all three workloads at 4--8\% higher p95; the lowest \jt{} at 1920\,MHz (24--29\% by the counter) at
1.2--1.3$\times$ p95; and a smaller saving below that.

The three measurements of Table~\ref{tab:clock} differ in a consistent direction; they are from the Ubuntu run, which has the CPU
counter and no wall reading, while the wall figure above is from the Windows pairs. The DC figure shows a larger saving than the counter, by
0.5--0.9 points at 2475\,MHz and 1.9--3.5 points at 990\,MHz, the direction expected from the positive, state-dependent offset of Section~\ref{sec:q1a}; we do not know which
instrument carries it. Adding the CPU package lowers the saving, since
the CPU draws 20--31\,W regardless of the GPU clock: at 990\,MHz on chat the counter shows a 3.2\% saving, the DC
meter 5.7\%, and GPU plus CPU a 7.0\% loss. On that one workload the sign of the conclusion depends on the boundary; on the other two the saving shrinks
to 3--6\% but stays positive.

\subsection{From the card to the wall}\label{sec:wall}

One early run recorded the wall, under WSL2, with the load generator on the same machine and the slot as a fitted
constant; we report it as an observation, not as a result. Serving Qwen3-1.7B at concurrency 4, 16 and 64, GPU power
was 214.6, 248.0 and 296.4\,W and wall power 333.6, 373.3 and 431.1\,W: the GPU was 64--69\% of the wall. \jt{}
differed 5.3-fold between concurrency 4 and 64 at the GPU and 5.7-fold at the wall.

The core grid recorded the wall next to the counter in every window; counter power here is counter energy over
window time. By the rule specified before the runs each of the 21
serving regimes (model by concurrency, and the six open-loop cells) was held out in turn and predicted from a line
fitted on the others together with the idle windows of the same launches; the fits are close to
$P_{\text{wall}} = 52\,\text{W} + 1.23\,P_{\text{NVML}}$, and the errors below are those of the 21 held-out
predictions, not of one line. Over 115 windows the median absolute error is 1.4\% and the
largest 4.9\%, inside the 5\% and 10\% set beforehand. In 35 of the 115 windows the plug missed more than 1\% of
its 1\,Hz reads; for those the plug's own energy counter was used, as written before the runs (on the windows with
no missed read it is 0.88\% below the integral on average). Strictly without those windows the errors are 1.6\%
and 4.7\% (80 windows). Three limits. There was no calibration ladder, so the idle windows stand
in for it. WSL2 has no RAPL, so the line has no CPU term; the residuals have the pattern a missing CPU term would give,
though CPU power was not measured: the line overstates
the wall by 1.4--3.2\% at one stream and understates it by 4.3\% for Qwen3-1.7B at 64 streams. A line fitted on load
cells alone misses the idle windows by 40\%, so the correction holds between about 173 and 293\,W of counter power
and not below. The three launches ran one after another in one session, so the errors are for held-out regimes of that session;
night-to-night variation is not sampled. The line is for this serving grid; the synthetic ladder of
Table~\ref{tab:ladder} is another load and another stream and need not follow it.

\section{Practice and effect}\label{sec:link}

\begin{table}[t]
\centering\small
\begin{tabular}{p{4.6cm}p{3.6cm}p{6.1cm}}
\toprule
Practice & Audited items (of 84) & Measured on our machine \\
\midrule
Energy from the difference of the NVML energy counter & 6, all on datacenter GPUs; two state a 100\,ms read
interval; other readers not assessed & on a consumer card, with a second reader of the counter: $-7\%$ of the
window at 10\,Hz with random gaps ($-11\%$ periodic), $-54\%$ at 100\,Hz (synthetic load, Windows); \jt{} under
vLLM $-1\%$ at 1\,Hz and $-5$ to $-9\%$ at 10\,Hz (periodic). Five tool configurations at defaults: no loss detected. Power integration unaffected by the polling in every
window tested \\
No comparison of a software reading with a physical meter & 82 & the counter reads above measured DC power: 1.4--3.2\% under serving load, 52--62\% at idle; unattributed,
instruments uncalibrated \\
GPU-only boundary & 43 & a clock lock saves 16.4\% at the GPU and 11.7\% at the wall; on chat at 0.32 of maximum
clock a 3.2\% saving by the counter is a 7.0\% loss with the CPU package included. Within one session wall power of held-out serving regimes follows
$52\,\text{W} + 1.23\,P_{\text{NVML}}$ within 5\% between 173 and 293\,W \\
\bottomrule
\end{tabular}
\caption{Audited practices that we also measured, on one RTX~5080 machine.}
\label{tab:link}
\end{table}

Table~\ref{tab:link} puts the two halves side by side for the three practices we have measured. It is meant to show
which omissions are cheap to close, not to correct anyone's published number. Idle treatment, window and
load regime are audited but not measured here.

\section{Reporting checklist}\label{sec:checklist}

From the audit fields and the measurements, a paper that reports LLM-inference energy should state:
(1)~the boundary of each figure and the rule that turns energy into \jt{} (which tokens, which window); (2)~the
interface by its call name and, for counters, whether energy is a counter difference or an integral of power, and
the read interval; (3)~every other process that read the energy counter during the window,
or that none did; (4)~the window and what happens to warm-up and idle; (5)~idle power and whether it is subtracted;
(6)~engine, driver and CUDA versions; (7)~power limit and clock state of the GPU; (8)~the load regime and achieved
concurrency; (9)~the clock used for integration and how it was checked; (10)~the number of repeats and their spread;
(11)~whether any figure was compared with a physical meter, and that meter's own stated error.

Measured against its own list, this draft states items (1), (2), (8) and (10), (3) for the observer, monitor and
control series only (for the other runs we did not record whether anything else read the counter), and (11) with
the PMD2X's stated error ($\pm0.5$\,A at 10\,A). It does not yet meet: (4) and (5) for the observer tables (warm-up
and idle are in the run scripts, not in the text); (6) the CUDA runtime is given only through the torch build; (7)
the clock state is given for the ladder and clock-lock tables and was unlocked, at the default 360\,W limit, for
the observer and monitor tables; (9) the integration clock is the Windows host or native Linux with chrony, and
was not checked against an external reference. Energy is \texttt{nvmlDeviceGetTotalEnergyConsumption}
differenced at the two ends of a window; power is \texttt{nvmlDeviceGetPowerUsage}; \jt{} is window energy over
output tokens completed in the window. Hardware state as recorded
in the run files: VBIOS 98.03.6c.00.24 in the 14 run plans that record it (one Linux plan holds the field truncated
to 98.03.6); power limit 360\,W, the default, never changed; PCIe Gen~4 x16 under load through the slot adapter.
GPU temperature was 49--70\,$^\circ$C in the Windows observer series (Table~\ref{tab:observer}), 54--72\,$^\circ$C
in the controls (Table~\ref{tab:controls}) and at most 58--69\,$^\circ$C per cell in the five clock-lock pairs; in
the serving series of Table~\ref{tab:monitor} only the first cell's temperature is summarised (50\,$^\circ$C, a
cold card). The plug meter is a Shelly Plug US Gen4, for which the vendor publishes no accuracy figure. The card
is an MSI GeForce RTX~5080 (PCI subsystem 1462:5310) in a prebuilt MSI Aegis~ZS2 desktop; its power supply is
850\,W, 80~PLUS Gold by the vendor's specification of that desktop (the unit's model is not given there and was not
read from its label).

\textbf{A self-test without hardware.} Run a steady GPU load. In one process read the energy counter at the start
and end of a 60\,s window and do nothing else; in a second window also integrate \texttt{GetPowerUsage} sampled
every 20\,ms, to have a reference. Repeat both with another process reading the energy counter at 10\,Hz. If the
counter difference falls with the second reader while the integral does not, the card and driver show the effect
of Section~\ref{sec:observer}.

\section{Limitations}\label{sec:limits}

One machine, one GPU, two driver versions, each on its own operating system. The observer and clock-lock results under serving use one model; five model builds enter only the
counter-against-DC and wall comparisons. Small $n$ (2 to 5 per cell; 20 pairs for the 1\,Hz test). The DC and AC meters are uncalibrated consumer
instruments; absolute joules are not claimed, and the discrepancy of Section~\ref{sec:q1a} could sit in either
instrument. The
reference of the observer and monitor tables is a fitted offset; only the controls of Table~\ref{tab:controls} use the measured slot feed. The slot adapter's 3.3\,V
path is unconfirmed. The synthetic partial load was unstable on Linux (9.3--10.0\,kJ per window with no reader). The
observer effect is shown for this card; an A100 showed no under-read in a
related test~\cite{dauner2026} and a workstation card did in another~\cite{sardi2026}, so it must be tested, not assumed, elsewhere. The audit's limits are in
Section~\ref{sec:audit}. Wall coverage and the multi-model repeats come from three engine launches in
one 10.5-hour session, not from three nights, with no calibration night and no CPU power reading.

\section{Data and code}

The data and code are at \url{https://github.com/kliukovkin/one-run-several-meters} (code under the MIT licence, data under CC BY 4.0). The release contains the codebook, both
coding passes with their quotations, the earlier codes of 2 December for comparison, the
coder instructions, the adjudication with reasons, the script that rebuilds every count in
Table~\ref{tab:audit}, the per-cell results and traces of every run cited, and the run scripts.

\end{document}